\documentclass[twocolumn]{aastex701}

\usepackage[table]{xcolor}

\begin{document}

\title{The Spectra Pointer: A Pointer Database for Stellar Spectroscopy}

\author[orcid=0000-0003-0179-9662]{Zachary Way}
\affiliation{Department of Physics and Astronomy, Georgia State University, Atlanta, GA 30303, USA}
\email[show]{zway1@gsu.edu}  

\author[orcid=0000-0003-3410-5794]{Ilija Medan} 
\affiliation{Canadian Institute for Theoretical Astrophysics, University of Toronto, Toronto, ON M5S-98H, Canada}
\email{ilija.medan@utoronto.ca}

\author[orcid=0009-0006-3626-7585]{Kayvon Sharifi}
\affiliation{Department of Physics and Astronomy, Georgia State University, Atlanta, GA 30303, USA}
\email{ksharifi1@gsu.edu}

\author[orcid=0000-0002-2437-2947]{S\'ebastien L\'epine}
\affiliation{Department of Physics and Astronomy, Georgia State University, Atlanta, GA 30303, USA}
\email{slepine@gsu.edu}

\author[orcid=0000-0002-0149-1302]{B\'arbara Rojas-Ayala}
\affiliation{Instituto de Alta Investigaci\'on, Universidad de Tarapac\'a, Casilla 7D, Arica, Chile}
\email{brojasayala@academicos.uta.cl}

\author[orcid=0000-0002-1085-753X]{Melodie Sloneker}
\affiliation{Department of Physics and Astronomy, Georgia State University, Atlanta, GA 30303, USA}
\email{msloneker1@gsu.edu}

\begin{abstract}
Public observatory archives now hold tens of millions of stellar spectra, but they are spread across dozens of archives that each use their own identifiers, metadata, coordinate precision and access methods. As a result, finding every existing spectrum of a given star is impractical. We present The Spectra Pointer, a cross-match database and web search tool that lists the public spectroscopic holdings of 59 independent archives, from large surveys such as LAMOST, SDSS, DESI and Gaia to observatory archives such as ESO, Keck, Gemini and MAST. A separate sync module for each archive collects its spectroscopic records and ties each one to a single identifier: the Gaia DR3 \textsc{source\_id}, or the Bright Star Catalogue designation for stars too bright for Gaia. Each record is matched first by resolving the archive's recorded target name through SIMBAD. If that fails, the record is matched by position, with Gaia proper motions propagated to the epoch of the observation. The database currently tracks 48.7 million spectra of 17.5 million stars. It spans more than a century of observations and wavelengths from X-rays to the far-infrared. Each entry links back to the data in its original archive, so a user can see every available spectrum of a star from a single search by name or Gaia \textsc{source\_id}. The Spectra Pointer is publicly available as a web application, and the full database is exported weekly as Parquet files.
\end{abstract}


\section{Introduction} \label{sec:intro}

Since the invention of the charge coupled device (CCD), astronomical data taken at observatories have been stored digitally. It is common for ground- and space-based observatories to publish their spectroscopic data publicly; however, these are held under heterogeneous conventions --- including different identifier schemes, metadata fields, levels of astronomical coordinate precision, some with public TAP/VO services and some without. As more spectroscopic data are collected, it quickly becomes intractable for an individual researcher to determine whether a particular star has been previously observed, let alone by which observatories. This information is necessary for designing novel research plans, combing through archival data, and writing proposals for observing time on large telescopes with limited budgets.

\begin{figure*}
    \centering
    \includegraphics[width=\linewidth]{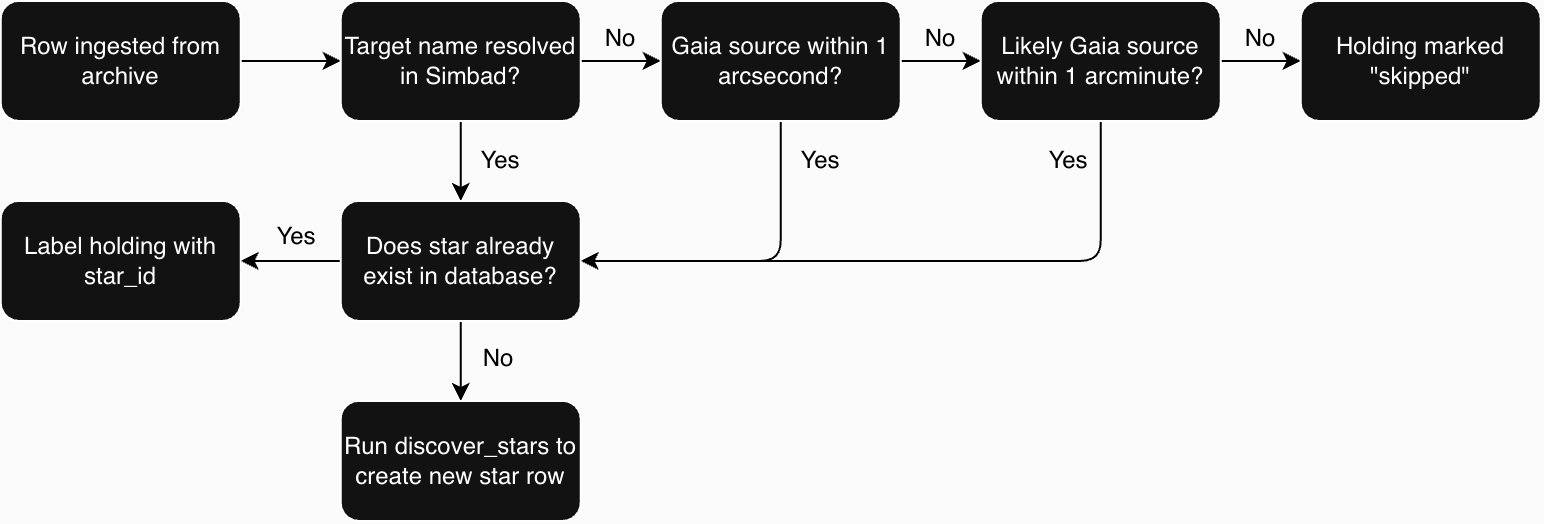}
    \caption{The Spectra Pointer ingestion flow.}
    \label{fig:flow}
\end{figure*}

The Spectra Pointer solves this by running an independent sync process for every public astronomical archive (59 are currently implemented) that collects spectroscopic observations and cross-matches each one to a canonical identifier, either the Gaia DR3 \textsc{source\_id} \citep{gaiadr3} or the star's designation in the Bright Stars Catalog \citep{hoffleit1991bsc}. First, stars are matched by a named identifier if the archive publishes one (via the SIMBAD database \citep{wenger2000simbad}). If the name cannot be resolved, the code falls back to a sky coordinate match (via a PostgreSQL q3c extension \citep{koposov2006q3c}). The result is a single Postgres table (\textsc{spectroscopy\_holdings}) that researchers can query by Gaia \textsc{source\_id} or common name to get a consolidated, deduplicated list of every archive holding a spectrum of that star, along with pointers back to the original data in each home archive. A public search webapp (built on this database) is deployed at \url{https://astro.gsu.edu/~way/spectra_pointer/}. This software is developed to be reusable infrastructure for anybody, using no proprietary access and minimal personal keys.

To our knowledge, no other tool aggregates stellar spectra at this scale. CDS' VizieR \citep{ochsenbein2000vizier} tool allows a user to search through associated data to look for spectra. However, their tool is based on internal table matching for published target lists. The Spectra Pointer, in contrast, directly searches each archive, matches the holding to a star internally, and aggregates the spectroscopic holdings. In short, The Spectra Pointer seeks out data that may not be well-documented or published but is publicly available on astronomical observatory archives. In \S\ref{sec:design} we describe the structure of the software, the cross match, and the implementation of the webapp. In \S\ref{sec:impact} we describe the current state of the data and the impact it could potentially have for the astronomical community.

\section{Software Design} \label{sec:design}

The software can be cleanly split into two sections, the cross-match database and The Spectra Pointer webapp. The code is documented publicly on GitHub at \url{https://github.com/zachway/spectra_pointer} and each version is archived via Zenodo at \citet{way_2026_22901594}.

\subsection{The Cross-Match Database} \label{sub:database}

Matching observatory data to a particular source on the sky is a notoriously difficult problem in astronomy. As new technology is developed, our view of the sky becomes sharper and deeper, allowing previously unresolved or dim objects to be tracked. Furthermore, stars do not stay in one place and have observable proper motions across the sky. In The Spectra Pointer these issues are accounted for by 1) trusting what observers wrote down as their target and 2) anchoring our cross match to the most complete survey of stars to date, the Gaia DR3 catalog.

The cross match process works as follows:

\begin{enumerate}
    \item An online archive is scanned for spectroscopy holdings
    \item Each holding is attempted to be resolved in the following order and added to the \textsc{spectroscopy\_holdings} table
    \begin{enumerate}
        \item A name match to the SIMBAD database which already has a mapped Gaia DR3 \textsc{source\_id}
        \item A fast sky coordinate match out to 1 arcsecond radius (proper motions from Gaia DR3 are propagated to the epoch of the spectroscopic observation). This is constrained enough to limit false-positives (although they do exist)
        \item A lower quality, 1 arcminute search with underlying match logic\footnote{If a star is 2 magnitudes brighter than other stars within 1', it is considered the target. If there are multiple stars of similar magnitude, it is left as ``needs\_review''.}
        \item If all of the above fail, the holding is stored as ``skipped''
    \end{enumerate}
    \item Once the holding is tied to a \textsc{source\_id}, the table \textsc{stars} is checked to see if a star already exists. If not, the row is created. If it does exist, \textsc{star\_id} is updated for the holding and the match method is tracked.
\end{enumerate}

\begin{figure*}
    \centering
    \includegraphics[width=\linewidth]{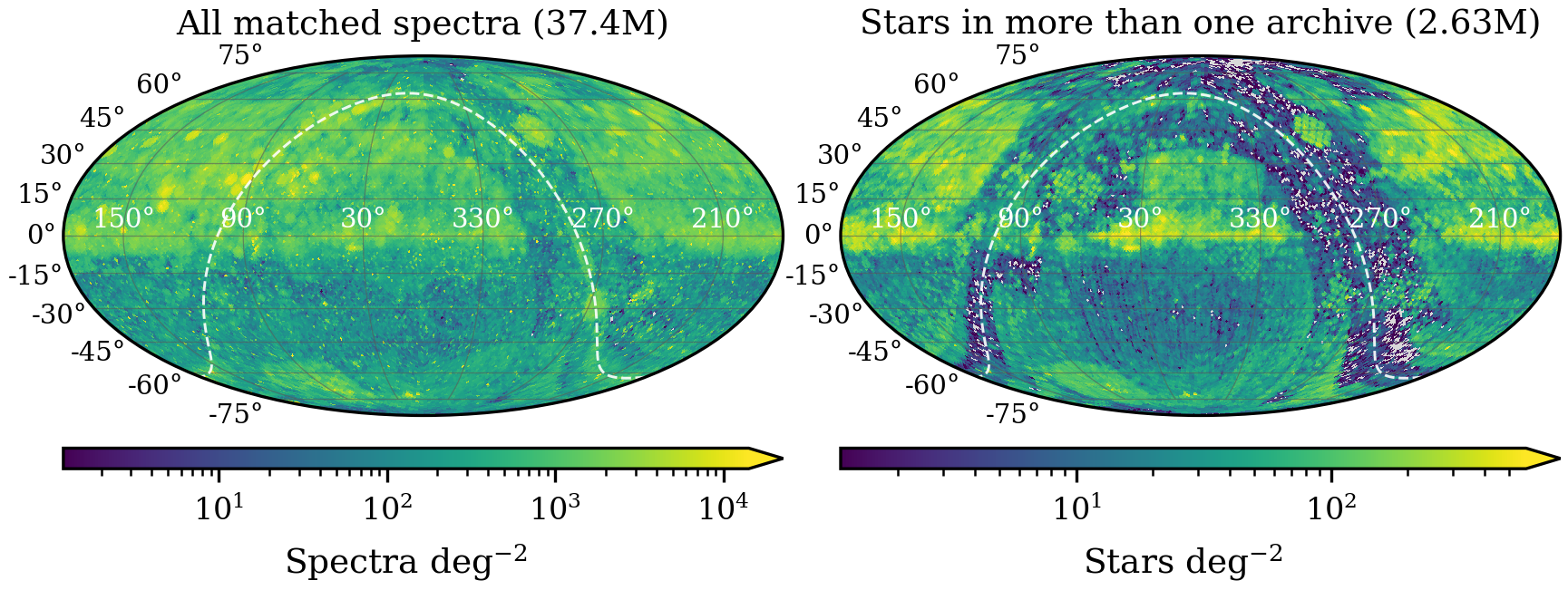}
    \caption{The sky distribution of stars tracked. \textit{Left Panel:} the distribution all stars. \textit{Right Panel:} the distribution of stars which exist in more than one archive.}
    \label{fig:sky}
\end{figure*}

This process is completed intermittently through the \textsc{sync} method and represented in Figure \ref{fig:flow}. Since the number of archives is large, we list them in Appendix~\ref{app:tracked}. Each archive has a ``pluggable'' module designed to query its particular database with its \textsc{fetch} method. Each has a running cursor that keeps track of what data has been accessed and checks for new public data whenever \textsc{sync} is called. This design allows a user to easily sync many databases in one command, but also makes it easy to implement new archives in the future.

Prioritizing the archive's named target allows the database to be based off of the Gaia archive\footnote{About 3,000 stars are too bright for Gaia and not included in Gaia DR3, in these cases the Bright Star Catalog (BSC) designation is used as the identifier. The BSC catalog fully covers the missing bright stars.} while still balancing issues with sky coordinate records that may arise during observations. For example some telescopes, especially older ones, only have pointing accuracy within an arcminute on the sky, but named targets can still be accurately matched -- the furthest named match to the star Gamma Cas is 19.4" away based on (inaccurate) observatory records. After matching all spectroscopic holdings, the database is less than a few GB in size.

We have attempted to create an exhaustive list of publicly available spectroscopic databases. However, there are several known gaps. Some surveys, such as the \textit{Gaia} XP spectra and \textit{Euclid}'s NISP, provide low-resolution spectra for extremely faint magnitude limits. For the initial release of \textit{The Spectra Pointer} we consider these out of scope as they contain orders of magnitude more spectra than are currently tracked. There are also several observatories which do not currently have a public database and thus we cannot catalog their spectra. We give a complete list of known gaps on the page \url{https://astro.gsu.edu/~way/spectra_pointer/status}.

\subsection{The Spectra Pointer Webapp}\label{sub:webapp}

\begin{figure*}
    \centering
    \includegraphics[width=\linewidth]{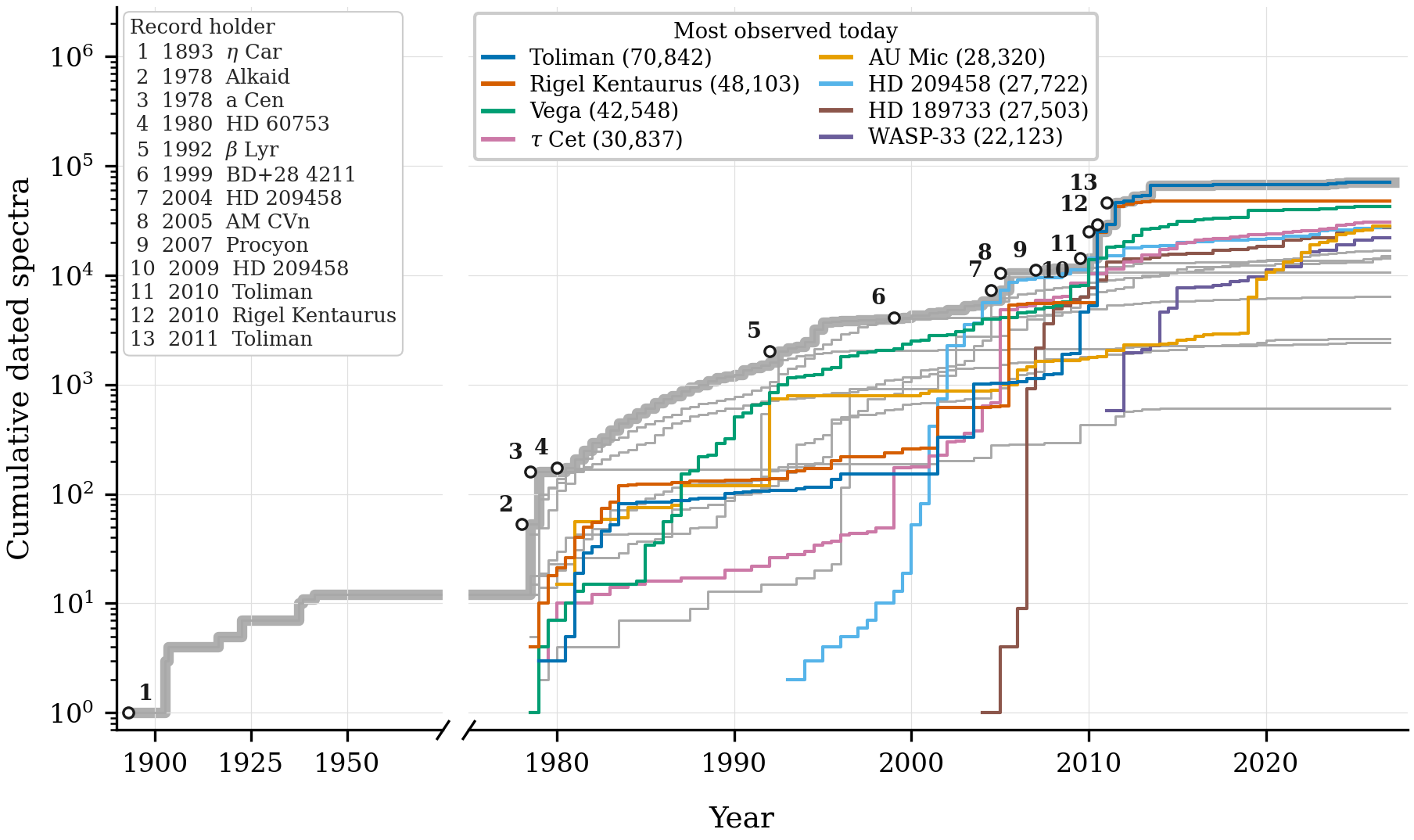}
    \caption{The most observed stars in The Spectra Pointer over time. Numbers mark the date when a new star becomes the most observed source. In the earliest years, the most observed sources are novae. In the late 20th century, the most observed stars tend to by standards. After the turn of the 21st centruy, spectroscopic observations are dominated by exoplanet host stars.}
    \label{fig:most}
\end{figure*}


The Spectra Pointer webapp is designed to maximize accessibility while limiting the total cost on Georgia State University's Physics and Astronomy Department web server. The webapp is built using Flask and consists of a simple search page with some other interesting plots and features. In order to limit API calls, the Postgres database is periodically exported to static \textsc{parquet} files. The Spectra Pointer accesses these files using DuckDB's \textsc{httpfs} extension. This architecture allows the data to be hosted on Georgia State's public server and queried by a local host, by a cloud service, or exported anywhere. For those wishing to access the \textsc{parquet} exports of the database directly, they can be found at \url{https://astro.gsu.edu/~way/spectra_data/} and are synced weekly.

A search in The Spectra Pointer can be done in several ways. A query by the name of a star or Gaia \textsc{source\_id} will attempt to find a star in the \textsc{stars} table and display the related holdings. Since match quality can never be guaranteed, the user is allowed to query unmatched records with a radial query, often revealing spectroscopic records with ill-defined coordinates or issues in the reported target name (e.g. ``GAMMA\_CAS\_/\_HD\_539'', ``Name\_of\_Object'', or ``BeetleJuiceAlpha''). Searches may also be completed in batch queries and downloaded in a CSV export, allowing for quick cross checks with astronomers' target lists. For these spectra that are unmatched to a source, there is a ``Triage'' tool on the webapp which allows users to manually classify spectroscopic records as stars, calibrations, or other sources.

Not every spectrum is directly downloadable as a singular file. The survey DESI DR1, for example, stores their data in large sets and search will direct a user to the full file. Other databases, such as the Gemini Observatory Archive, require a personal key to access the data. In these cases we direct the user to the database website where they can access the data after logging in.

\section{Research Impact Statement}\label{sec:impact}

This work will provide stellar astronomers with a tool that is both broad and deep, tracking 17.5 million stars and 48.7 million spectra, with 37.4 million spectra matched to a star. An astronomer who studies a particular source can now immediately search to see if their source has been observed, and obtain links to the public archive for data retrieval. This breadth of coverage is relevant for time-domain astronomy, where a source can be characterized without the need for additional follow-up, as well as for inter-archival comparison and validation. In Figure \ref{fig:sky} we show the sky distribution of the full set of tracked stars as well as those with spectra from more than one archive.

The depth of the data is staggering. At the time of writing, the most observed star is Toliman with more than 70,000 spectra. The earliest spectra in the archive come from digitized photometric plates of Eta Carinae's eruption dating back to 1893. TW Hydrae has the broadest wavelength coverage, with overlapping data taken from the x-ray to the far infrared. Figure \ref{fig:most} displays the most observed stars by showing the stars with the most aggregate spectra over the past $\sim$100 years. The Spectra Pointer allows a user to, at a glance, see all the available spectra for a particular source.











\section{AI Usage Disclosure}\label{sec:AI}

Claude's Sonnet 5 and Opus 5.5 were used to develop the software throughout the codebase. Sonnet 5 was also used to generate some of the text in the Abstract as well as for formatting and copy-editing the figures and tables. The paper was written and the code was reviewed by the authors.

\begin{acknowledgments}
This research has made use of the SIMBAD database, operated at CDS, Strasbourg, France.

For their feedback during development, I would like to acknowledge Aman Kar, Jamie Tayar, Andrew Tkachenko, Colin Kane, Akshat Chaturvedi, Mahir Patel, Lucy (Yuxi) Lu, Stefan Arseneau, Alex Ji, Doug Gies, Russel White, Todd Henry, Wei-Chun Jao, Thomas Rivinius, Dietrich Baade, Clio Gielen, Juna Kollmeier, and Andy Casey.

I would like to send my heartfelt gratitude to Chad Gottuso for designing the logo and his support over the years. Lastly, I would like to remember our mascot Gunner, the only dog in the Way family to ever point.
\end{acknowledgments}

\begin{contribution}

The Spectra Pointer was developed by ZW, with code review and feedback from IM, KS, SL, BRA, and MS. ZW wrote the manuscript with feedback from all authors and Claude.

\end{contribution}


\software{Astropy \citep{astropy2013,astropy2018,astropy2022},
          astroquery \citep{ginsburg2019astroquery},
          PyVO (\url{https://github.com/astropy/pyvo}),
          NumPy \citep{harris2020numpy},
          SciPy \citep{virtanen2020scipy},
          Matplotlib \citep{hunter2007matplotlib},
          HEALPix \citep{gorski2005healpix},
          healpy \citep{zonca2019healpy},
          astropy-healpix (\url{https://github.com/astropy/astropy-healpix}),
          PostgreSQL (\url{https://www.postgresql.org}),
          Q3C \citep{koposov2006q3c},
          psycopg (\url{https://www.psycopg.org}),
          DuckDB \citep{raasveldt2019duckdb},
          Flask (\url{https://flask.palletsprojects.com}),
          Gunicorn (\url{https://gunicorn.org}),
          Plotly.js (\url{https://plotly.com/javascript}),
          skyplothelper (\url{https://github.com/pjcigan/skyplothelper}),
          mdwarf\_contin (\url{https://github.com/imedan/mdwarf_contin}),
          Requests (\url{https://requests.readthedocs.io}),
          Beautiful Soup (\url{https://www.crummy.com/software/BeautifulSoup}),
          h5py (\url{https://www.h5py.org})
          }

\appendix

\section{Tracked Archives}\label{app:tracked}
The Spectra Pointer currently tracks 59 independent astronomical archives. The following table lists the archives and the number of spectra tracked for each.

\startlongtable
\begin{deluxetable*}{lllr}
\tablecaption{Archives tracked by The Spectra Pointer\label{tab:archives}}
\tablehead{\colhead{Archive} & \colhead{Instruments} & \colhead{Reference} & \colhead{Entries}}
\startdata
\parbox[t]{4.0cm}{\raggedright LAMOST DR11 (LRS)} & \parbox[t]{7.6cm}{\raggedright LAMOST low-resolution spectrographs} & \parbox[t]{3.4cm}{\raggedright \citet{cui2012lamost}} & 11,570,626 \\
\parbox[t]{4.0cm}{\raggedright DESI DR1 (MWS)} & \parbox[t]{7.6cm}{\raggedright DESI} & \parbox[t]{3.4cm}{\raggedright \citet{koposov2025desi}} & 5,153,195 \\
\parbox[t]{4.0cm}{\raggedright LAMOST DR11 (MRS)} & \parbox[t]{7.6cm}{\raggedright LAMOST medium-resolution spectrographs} & \parbox[t]{3.4cm}{\raggedright \citet{liu2020lamostmrs}} & 5,140,907 \\
\parbox[t]{4.0cm}{\raggedright SDSS Legacy Optical} & \parbox[t]{7.6cm}{\raggedright SDSS and BOSS spectrographs} & \parbox[t]{3.4cm}{\raggedright \citet{smee2013boss,abdurrouf2022dr17}} & 4,509,354 \\
\parbox[t]{4.0cm}{\raggedright SDSS-V Optical} & \parbox[t]{7.6cm}{\raggedright BOSS} & \parbox[t]{3.4cm}{\raggedright \citet{sdss2025dr19}} & 3,570,466 \\
\parbox[t]{4.0cm}{\raggedright ESO Science Archive (Phase 3)} & \parbox[t]{7.6cm}{\raggedright GIRAFFE, HARPS, X-shooter, VIMOS, FORS1/2, UVES, FEROS, NIRPS, ESPRESSO, EFOSC2, KMOS, CRIRES, SOFI, MUSE, SINFONI} & \parbox[t]{3.4cm}{\raggedright \citet{romaniello2018eso}} & 2,421,598 \\
\parbox[t]{4.0cm}{\raggedright ESO Science Archive (raw)} & \parbox[t]{7.6cm}{\raggedright HARPS, X-shooter, NIRPS, SOFI, ISAAC, CRIRES, EFOSC2, UVES, FORS1/2, FEROS, VISIR, TIMMI2, EMMI, ESPRESSO, NACO, GRAVITY, CES, SPHERE, ERIS, SOXS} & \parbox[t]{3.4cm}{\raggedright \citet{romaniello2018eso}} & 2,269,245 \\
\parbox[t]{4.0cm}{\raggedright IRTF Legacy Archive} & \parbox[t]{7.6cm}{\raggedright SpeX, CSHELL} & \parbox[t]{3.4cm}{\raggedright \citet{rayner2003spex,greene1993cshell}} & 1,643,181 \\
\parbox[t]{4.0cm}{\raggedright Keck Observatory Archive} & \parbox[t]{7.6cm}{\raggedright NIRSPEC, HIRES, MOSFIRE, LRIS, NIRES, OSIRIS, DEIMOS, KPF, ESI} & \parbox[t]{3.4cm}{\raggedright \href{https://koa.ipac.caltech.edu}{\nolinkurl{koa.ipac.caltech.edu}}} & 1,621,318 \\
\parbox[t]{4.0cm}{\raggedright OIRSA (CfA)} & \parbox[t]{7.6cm}{\raggedright Hectospec, Hectochelle, CfA Digital Speedometers, FAST} & \parbox[t]{3.4cm}{\raggedright \href{https://oirsa.cfa.harvard.edu}{\nolinkurl{oirsa.cfa.harvard.edu}}} & 1,295,203 \\
\parbox[t]{4.0cm}{\raggedright Lick/Mt.\ Hamilton Data Repository} & \parbox[t]{7.6cm}{\raggedright APF (Levy), Shane 3-m spectrographs} & \parbox[t]{3.4cm}{\raggedright \href{https://mthamilton.ucolick.org/data/}{\nolinkurl{mthamilton.ucolick.org/data}}} & 1,184,450 \\
\parbox[t]{4.0cm}{\raggedright GALAH DR4} & \parbox[t]{7.6cm}{\raggedright HERMES (AAT)} & \parbox[t]{3.4cm}{\raggedright \citet{buder2025galah}} & 1,085,520 \\
\parbox[t]{4.0cm}{\raggedright Gaia DR3 RVS} & \parbox[t]{7.6cm}{\raggedright RVS} & \parbox[t]{3.4cm}{\raggedright \citet{gaiadr3,katz2023rvs}} & 999,645 \\
\parbox[t]{4.0cm}{\raggedright NOIRLab Astro Data Archive} & \parbox[t]{7.6cm}{\raggedright Goodman, CTIO 1.5-m Echelle, CHIRON, TripleSpec, ARCoIRIS, COSMOS, KOSMOS, SAMI} & \parbox[t]{3.4cm}{\raggedright \citet{seaman2002noao}} & 903,422 \\
\parbox[t]{4.0cm}{\raggedright CFHT (CADC)} & \parbox[t]{7.6cm}{\raggedright SPIRou, ESPaDOnS, MOS, OSIS, FTS, GECKO, TIGER, SIS, PUMA, and 7 others} & \parbox[t]{3.4cm}{\raggedright \href{https://www.cadc-ccda.hia-iha.nrc-cnrc.gc.ca}{\nolinkurl{www.cadc-ccda.hia-iha.nrc-cnrc.gc.ca}}} & 819,225 \\
\parbox[t]{4.0cm}{\raggedright SDSS-V APOGEE} & \parbox[t]{7.6cm}{\raggedright APOGEE} & \parbox[t]{3.4cm}{\raggedright \citet{majewski2017apogee,sdss2025dr19}} & 657,135 \\
\parbox[t]{4.0cm}{\raggedright GTC Public Archive} & \parbox[t]{7.6cm}{\raggedright EMIR, OSIRIS, MEGARA, HORuS, CanariCam} & \parbox[t]{3.4cm}{\raggedright \href{https://gtc.sdc.cab.inta-csic.es}{\nolinkurl{gtc.sdc.cab.inta-csic.es}}} & 571,552 \\
\parbox[t]{4.0cm}{\raggedright RAVE DR6} & \parbox[t]{7.6cm}{\raggedright RAVE (6dF)} & \parbox[t]{3.4cm}{\raggedright \citet{steinmetz2020rave}} & 517,268 \\
\parbox[t]{4.0cm}{\raggedright MAST} & \parbox[t]{7.6cm}{\raggedright HST (STIS, COS, WFC3, ACS, NICMOS, FOS, GHRS, FOC), IUE, FUSE, EUVE, HUT, ORFEUS (BEFS, TUES), WUPPE} & \parbox[t]{3.4cm}{\raggedright \href{https://archive.stsci.edu}{\nolinkurl{archive.stsci.edu}}} & 452,271 \\
\parbox[t]{4.0cm}{\raggedright Gemini (CADC)} & \parbox[t]{7.6cm}{\raggedright GNIRS, GMOS-N/S, Phoenix, GPI, NIRI, NIFS, Flamingos-2, GRACES, MAROON-X, Michelle, TEXES, T-ReCS, GHOST, FLAMINGOS, CIRPASS, bHROS, OSCIR} & \parbox[t]{3.4cm}{\raggedright \citet{hirst2016gemini}} & 449,141 \\
\parbox[t]{4.0cm}{\raggedright PolarBase} & \parbox[t]{7.6cm}{\raggedright ESPaDOnS, Narval, neo-Narval, SPIRou, HARPSpol} & \parbox[t]{3.4cm}{\raggedright \citet{petit2014polarbase}} & 346,273 \\
\parbox[t]{4.0cm}{\raggedright ING Archive (CASU)} & \parbox[t]{7.6cm}{\raggedright ISIS (WHT)} & \parbox[t]{3.4cm}{\raggedright \href{http://casu.ast.cam.ac.uk/casuadc/ingarch/}{\nolinkurl{casu.ast.cam.ac.uk/casuadc/ingarch}}} & 339,324 \\
\parbox[t]{4.0cm}{\raggedright DAO (CADC)} & \parbox[t]{7.6cm}{\raggedright McKellar Spectrograph, Cassegrain Spectrograph/Spectropolarimeter, Radial-Velocity Scanner} & \parbox[t]{3.4cm}{\raggedright \href{https://www.cadc-ccda.hia-iha.nrc-cnrc.gc.ca}{\nolinkurl{www.cadc-ccda.hia-iha.nrc-cnrc.gc.ca}}} & 265,181 \\
\parbox[t]{4.0cm}{\raggedright MAST (JWST)} & \parbox[t]{7.6cm}{\raggedright NIRSpec, NIRCam, NIRISS, MIRI} & \parbox[t]{3.4cm}{\raggedright \citet{gardner2023jwst}} & 217,235 \\
\parbox[t]{4.0cm}{\raggedright LBT Archive} & \parbox[t]{7.6cm}{\raggedright MODS, LUCI, PEPSI} & \parbox[t]{3.4cm}{\raggedright \href{https://archive.lbto.org}{\nolinkurl{archive.lbto.org}}} & 141,494 \\
\parbox[t]{4.0cm}{\raggedright SOPHIE (OHP)} & \parbox[t]{7.6cm}{\raggedright SOPHIE} & \parbox[t]{3.4cm}{\raggedright \citet{perruchot2008sophie}} & 140,108 \\
\parbox[t]{4.0cm}{\raggedright IRSA mission collections} & \parbox[t]{7.6cm}{\raggedright SOFIA (FORCAST, EXES, FLITECAM), IRAS LRS, ISO SWS, Spitzer IRS, Herschel HIFI, Blanco Hydra, IRTF} & \parbox[t]{3.4cm}{\raggedright \href{https://irsa.ipac.caltech.edu}{\nolinkurl{irsa.ipac.caltech.edu}}} & 131,759 \\
\parbox[t]{4.0cm}{\raggedright TNG Archive (IA2)} & \parbox[t]{7.6cm}{\raggedright HARPS-N} & \parbox[t]{3.4cm}{\raggedright \citet{cosentino2012harpsn}} & 123,560 \\
\parbox[t]{4.0cm}{\raggedright Mercator Archive} & \parbox[t]{7.6cm}{\raggedright HERMES} & \parbox[t]{3.4cm}{\raggedright \citet{raskin2011hermes}} & 119,584 \\
\parbox[t]{4.0cm}{\raggedright IRTF Archive (IRSA)} & \parbox[t]{7.6cm}{\raggedright SpeX} & \parbox[t]{3.4cm}{\raggedright \citet{rayner2003spex}} & 89,124 \\
\parbox[t]{4.0cm}{\raggedright SAAO/SALT Data Archive} & \parbox[t]{7.6cm}{\raggedright HRS} & \parbox[t]{3.4cm}{\raggedright \citet{crause2014salt}} & 48,487 \\
\parbox[t]{4.0cm}{\raggedright JVO (NAOJ)} & \parbox[t]{7.6cm}{\raggedright Subaru HDS} & \parbox[t]{3.4cm}{\raggedright \citet{noguchi2002hds}} & 43,212 \\
\parbox[t]{4.0cm}{\raggedright Asiago Archive (IA2)} & \parbox[t]{7.6cm}{\raggedright Asiago Echelle} & \parbox[t]{3.4cm}{\raggedright \href{https://www.ia2.inaf.it}{\nolinkurl{www.ia2.inaf.it}}} & 41,419 \\
\parbox[t]{4.0cm}{\raggedright BeSS} & \parbox[t]{7.6cm}{\raggedright 681 distinct amateur and professional setups} & \parbox[t]{3.4cm}{\raggedright \citet{neiner2011bess}} & 40,907 \\
\parbox[t]{4.0cm}{\raggedright JVO (NAOJ)} & \parbox[t]{7.6cm}{\raggedright Subaru MOIRCS} & \parbox[t]{3.4cm}{\raggedright \citet{suzuki2008moircs}} & 36,604 \\
\parbox[t]{4.0cm}{\raggedright XMM-Newton Science Archive} & \parbox[t]{7.6cm}{\raggedright RGS1, RGS2} & \parbox[t]{3.4cm}{\raggedright \citet{denherder2001rgs}} & 34,146 \\
\parbox[t]{4.0cm}{\raggedright AAT Archive (Data Central)} & \parbox[t]{7.6cm}{\raggedright AAOmega (2dF)} & \parbox[t]{3.4cm}{\raggedright \citet{sharp2006aaomega}} & 31,112 \\
\parbox[t]{4.0cm}{\raggedright LCO Science Archive} & \parbox[t]{7.6cm}{\raggedright NRES} & \parbox[t]{3.4cm}{\raggedright \citet{siverd2018nres}} & 30,161 \\
\parbox[t]{4.0cm}{\raggedright LCO Science Archive} & \parbox[t]{7.6cm}{\raggedright FLOYDS} & \parbox[t]{3.4cm}{\raggedright \citet{brown2013lcogt}} & 29,874 \\
\parbox[t]{4.0cm}{\raggedright IRTF Archive (IRSA)} & \parbox[t]{7.6cm}{\raggedright iSHELL} & \parbox[t]{3.4cm}{\raggedright \citet{rayner2022ishell}} & 28,682 \\
\parbox[t]{4.0cm}{\raggedright Gemini Observatory Archive} & \parbox[t]{7.6cm}{\raggedright GHOST} & \parbox[t]{3.4cm}{\raggedright \citet{hirst2016gemini}} & 23,505 \\
\parbox[t]{4.0cm}{\raggedright NEID Archive} & \parbox[t]{7.6cm}{\raggedright NEID} & \parbox[t]{3.4cm}{\raggedright \citet{schwab2016neid}} & 23,038 \\
\parbox[t]{4.0cm}{\raggedright Spitzer Heritage Archive} & \parbox[t]{7.6cm}{\raggedright IRS, MIPS-SED} & \parbox[t]{3.4cm}{\raggedright \citet{houck2004irs}} & 22,484 \\
\parbox[t]{4.0cm}{\raggedright Ond\v{r}ejov VO Archive} & \parbox[t]{7.6cm}{\raggedright CCD700 (Coud\'e)} & \parbox[t]{3.4cm}{\raggedright \href{http://voarchive.asu.cas.cz/}{\nolinkurl{voarchive.asu.cas.cz}}} & 22,478 \\
\parbox[t]{4.0cm}{\raggedright NOT FITS Archive} & \parbox[t]{7.6cm}{\raggedright FIES} & \parbox[t]{3.4cm}{\raggedright \citet{telting2014fies}} & 19,547 \\
\parbox[t]{4.0cm}{\raggedright Calar Alto Archive} & \parbox[t]{7.6cm}{\raggedright CARMENES VIS, NIR} & \parbox[t]{3.4cm}{\raggedright \citet{quirrenbach2014carmenes}} & 18,408 \\
\parbox[t]{4.0cm}{\raggedright Gemini Observatory Archive} & \parbox[t]{7.6cm}{\raggedright IGRINS} & \parbox[t]{3.4cm}{\raggedright \citet{hirst2016gemini}} & 17,694 \\
\parbox[t]{4.0cm}{\raggedright ELODIE (OHP)} & \parbox[t]{7.6cm}{\raggedright ELODIE} & \parbox[t]{3.4cm}{\raggedright \citet{moultaka2004elodie}} & 16,246 \\
\parbox[t]{4.0cm}{\raggedright GAVO Data Center} & \parbox[t]{7.6cm}{\raggedright Flash/Heros} & \parbox[t]{3.4cm}{\raggedright \href{https://dc.g-vo.org}{\nolinkurl{dc.g-vo.org}}} & 14,573 \\
\parbox[t]{4.0cm}{\raggedright VizieR Associated Data} & \parbox[t]{7.6cm}{\raggedright 116 distinct instruments from published spectra} & \parbox[t]{3.4cm}{\raggedright \citet{ochsenbein2000vizier}} & 13,199 \\
\parbox[t]{4.0cm}{\raggedright SVO stellar libraries} & \parbox[t]{7.6cm}{\raggedright GAUDI, MILES, XSL, CaT, SpeX Prism Library, STELIB, Gaia FGK Benchmarks, and 5 others} & \parbox[t]{3.4cm}{\raggedright \href{https://svo2.cab.inta-csic.es/vocats}{\nolinkurl{svo2.cab.inta-csic.es/vocats}}} & 6,837 \\
\parbox[t]{4.0cm}{\raggedright HPOL (STScI)} & \parbox[t]{7.6cm}{\raggedright HPOL} & \parbox[t]{3.4cm}{\raggedright \href{https://archive.stsci.edu/hpol}{\nolinkurl{archive.stsci.edu/hpol}}} & 4,836 \\
\parbox[t]{4.0cm}{\raggedright Chandra Data Archive} & \parbox[t]{7.6cm}{\raggedright HETG, LETG} & \parbox[t]{3.4cm}{\raggedright \citet{weisskopf2002chandra}} & 3,266 \\
\parbox[t]{4.0cm}{\raggedright GAVO Data Center} & \parbox[t]{7.6cm}{\raggedright FEROS (1999 commissioning/GTO)} & \parbox[t]{3.4cm}{\raggedright \href{https://dc.g-vo.org}{\nolinkurl{dc.g-vo.org}}} & 2,359 \\
\parbox[t]{4.0cm}{\raggedright Ritter Observatory (PREST)} & \parbox[t]{7.6cm}{\raggedright Ritter Echelle, LDS} & \parbox[t]{3.4cm}{\raggedright \href{http://astro1.panet.utoledo.edu/~wwritter/archive/}{\nolinkurl{astro1.panet.utoledo.edu/~wwritter/archive}}} & 2,201 \\
\parbox[t]{4.0cm}{\raggedright IACOB Database} & \parbox[t]{7.6cm}{\raggedright FIES (NOT), HERMES (Mercator)} & \parbox[t]{3.4cm}{\raggedright \citet{simondiaz2011iacob}} & 1,255 \\
\parbox[t]{4.0cm}{\raggedright FAI Kazakhstan VO} & \parbox[t]{7.6cm}{\raggedright AZT-8, TCO eShel} & \parbox[t]{3.4cm}{\raggedright \href{https://dachs.fai.kz}{\nolinkurl{dachs.fai.kz}}} & 1,184 \\
\parbox[t]{4.0cm}{\raggedright Ond\v{r}ejov VO Archive} & \parbox[t]{7.6cm}{\raggedright HEROS} & \parbox[t]{3.4cm}{\raggedright \href{http://voarchive.asu.cas.cz/}{\nolinkurl{voarchive.asu.cas.cz}}} & 1,010 \\
\parbox[t]{4.0cm}{\raggedright NOVA (Argentine VO)} & \parbox[t]{7.6cm}{\raggedright REOSC (CASLEO), FIRE, GNIRS, and 4 others} & \parbox[t]{3.4cm}{\raggedright \href{https://nova.fcaglp.unlp.edu.ar}{\nolinkurl{nova.fcaglp.unlp.edu.ar}}} & 955 \\
\parbox[t]{4.0cm}{\raggedright CARMENES template library} & \parbox[t]{7.6cm}{\raggedright CARMENES VIS, NIR} & \parbox[t]{3.4cm}{\raggedright \citet{nagel2023carmenes}} & 674 \\
\parbox[t]{4.0cm}{\raggedright CARMENES input catalog} & \parbox[t]{7.6cm}{\raggedright CARMENES VIS, NIR} & \parbox[t]{3.4cm}{\raggedright \citet{reiners2018carmenes}} & 630 \\
\parbox[t]{4.0cm}{\raggedright CARMENES GTO DR1} & \parbox[t]{7.6cm}{\raggedright CARMENES VIS} & \parbox[t]{3.4cm}{\raggedright \citet{ribas2023carmenes}} & 350
\enddata
\tablecomments{Archives are ordered by number of entries. Entries are all spectroscopic holdings recorded for each archive (49,329,697 in total), including the 33,196,765 matched to a star and those flagged for review or not yet matched. Where no paper describes an archive, we cite its principal instrument or survey paper, or, failing that, give its URL. Instrument names are as recorded in each archive. WEAVE, 4MOST, and the general Anglo-Australian Telescope Archive are monitored but have no public data yet.}
\end{deluxetable*}

\bibliography{paper}{}
\bibliographystyle{aasjournalv7}

\end{document}